\documentclass[aps,prc,nofootinbib,floatfix,superscriptaddress,longbibliography,reprint]{revtex4-2}

\usepackage{graphicx}
\usepackage[caption=false]{subfig}
\usepackage{dcolumn}
\usepackage{amsmath}
\usepackage{amssymb}
\usepackage{psfrag}
\usepackage{epsfig}
\usepackage{epsf}
\usepackage{float}
\usepackage{slashed}
\usepackage{wasysym}
\usepackage{xcolor}
\usepackage{multirow}
\usepackage{braket}

\usepackage{times}
\usepackage{txfonts}

\usepackage{isotope}
\usepackage{physics}
\usepackage{xcolor}
\usepackage{amsmath}
\usepackage{multirow}
\usepackage{mathtools}
\usepackage{tikz}
\usepackage{float}
\usepackage{comment}
\usepackage{todonotes}

\usetikzlibrary{arrows.meta} 
\usetikzlibrary{arrows}

\DeclareMathAlphabet{\curly}{OMS}{cmsy}{m}{n}

\definecolor{linkcolor}{RGB}{0,0,225}
\usepackage[pdfpagelabels, pdfencoding=auto, psdextra]{hyperref}
\hypersetup{%
    pdfsubject = Paper,
    unicode = true,
    breaklinks = true,
    colorlinks = true,
    linkcolor = linkcolor,
    citecolor = linkcolor,
    menucolor = linkcolor,
    urlcolor = linkcolor
}

\usepackage{orcidlink}

\usepackage[capitalize]{cleveref}
\usepackage{siunitx}

\newcommand{\SDbra}{\bra{\mathrm{SD}}}
\newcommand{\SDket}{\ket{\mathrm{SD}}}

\newcommand{\HFbra}{\bra{\mathrm{HF}}}
\newcommand{\HFket}{\ket{\mathrm{HF}}}

\newcommand{\RPAket}{\ket{\mathrm{RPA}}}

\newcommand{\redbra}[1]{\langle #1  \vert \vert}
\newcommand{\redket}[1]{\vert \vert #1 \rangle}

\newcommand{\Xamp}{X_{ph}^\omega}
\newcommand{\Yamp}{Y_{ph}^\omega}

\newcommand{\Xcal}{\mathcal{X}_{ph, p'h'}^\omega}
\newcommand{\Ycal}{\mathcal{Y}_{ph, p'h'}^\omega}

\newcommand{\NLO}[1]{\mathrm{N}^{#1}\mathrm{LO}}

\newcommand{\RPAenergy}{E_\omega^\mathrm{RPA}}
\newcommand{\SRPAenergy}{E_\omega^\mathrm{SRPA}}
\newcommand{\TDAenergy}{E_\omega^\mathrm{TDA}}

\newcommand{\twophenergy}{\smash{E_{2p2h}^\mathrm{max}}}
\newcommand{\twophenergynum}[1]{\smash{E_{2p2h}^\mathrm{max} = #1 \, \mathrm{MeV}}}

\newcommand{\MeV}{\, \mathrm{MeV}}

\newcommand{\nucl}[2]{\smash{^\mathrm{#2} \mathrm{#1}}}

\definecolor{TUdesign}{HTML}{008877}
\definecolor{TUdesignPP}{RGB}{69, 151, 160}
\definecolor{crimson}{HTML}{DC143C}
\definecolor{royalblue}{HTML}{4169E1}
\definecolor{darkorange}{HTML}{FF8C00}
\definecolor{hotpink}{HTML}{FF69B4}
\definecolor{yellowgreen}{HTML}{9ACD32}
\definecolor{mediumorchid}{HTML}{BA55D3}
\definecolor{limegreen}{HTML}{32CD32}
\definecolor{deepskyblue}{HTML}{00BFFF}
\definecolor{salmon}{HTML}{FA8072}
\definecolor{cornflowerblue}{HTML}{6495ED}
\definecolor{pinkPP}{HTML}{DE9CB7}
\definecolor{dimgray}{RGB}{105, 105, 105}
\definecolor{rainbow0}{HTML}{6D9CE2}
\definecolor{rainbow1}{HTML}{27A71C}
\definecolor{rainbow2}{HTML}{F5B53D}
\definecolor{rainbow3}{HTML}{E74141}
\definecolor{rainbow4}{HTML}{821062}
\definecolor{tdacolor}{HTML}{E178C5}
\definecolor{stdacolor0}{HTML}{C3409E}
\definecolor{stdacolor1}{HTML}{29A5CA}

\begin{document}

\title{\textit{Ab Initio} Description of Collective Excitations in the In-Medium (S)RPA and CI}

\author{Michelle Müller \, \orcidlink{0009-0000-4389-2473}}
\email{michelle.mueller@physik.tu-darmstadt.de}
\affiliation{Institut f\"ur Kernphysik, Fachbereich Physik, Technische Universit\"at Darmstadt, Schlossgartenstr. 2, 64289 Darmstadt, Germany}
\affiliation{Helmholtz Forschungsakademie Hessen f\"ur FAIR, GSI Helmholtzzentrum, 64289 Darmstadt, Germany}

\author{Cedric Wenz \, \orcidlink{0009-0004-5505-7853}}
\email{cedric.wenz@physik.tu-darmstadt.de}
\affiliation{Institut f\"ur Kernphysik, Fachbereich Physik, Technische Universit\"at Darmstadt, Schlossgartenstr. 2, 64289 Darmstadt, Germany}

\author{Robert Roth \, \orcidlink{0000-0003-4991-712X}}
\email{robert.roth@physik.tu-darmstadt.de}
\affiliation{Institut f\"ur Kernphysik, Fachbereich Physik, Technische Universit\"at Darmstadt, Schlossgartenstr. 2, 64289 Darmstadt, Germany}
\affiliation{Helmholtz Forschungsakademie Hessen f\"ur FAIR, GSI Helmholtzzentrum, 64289 Darmstadt, Germany}

\date{\today}

\begin{abstract}

We present two novel in-medium based \textit{ab initio} approaches for the calculation of transition strengths in the giant-resonance region: the in-medium random-phase approximation (IM-RPA) with its extension to second order (IM-SRPA), and the in-medium configuration interaction (IM-CI) combined with the Lanczos strength-function method. By merging the IM-SRG with (S)RPA, we address the challenge of a proper treatment of correlations in the ground state. We show that in the in-medium based version, (S)RPA can be reduced to the simpler (second-order) Tamm-Dancoff approximation, yielding a considerable improvement in computational efficiency and resolving issues with SRPA instabilities. We present transition strengths for the nuclei $\nucl{O}{16}$, $\nucl{Ca}{40}$, and $\nucl{Ca}{48}$, and benchmark our results against experimental data. In a next step, we show that these IM-SRG based equations-of-motion methods are formally and numerically equivalent to IM-CI calculations for the strength distributions.  Since IM-CI can directly access higher-order particle-hole excitations, we explore the convergence of strength distributions with respect to the excitation rank, for the first time considering up to four-particle-four-hole contributions.

\end{abstract}

\maketitle

% #########################################################################
\section{Introduction \label{sec: Introduction}}

A topic of great interest in nuclear physics is the investigation of giant resonances, yielding insight into fundamental nuclear properties such as the dipole polarizability \cite{Piekarewicz2012, Miorelli2018, Miorelli2016, Birkhan2017}, the incompressibility \cite{Garg2018, Blaizot1980, Li2007, Piekarewicz2002}, and deformation effects \cite{Berman1975, Kleinig2008, Yoshida2013, Maruhn2005}. Traditionally, the random-phase approximation (RPA) represents a convenient tool to describe such collective excitations. It provides access to nuclear transition strengths by constructing excited states via one-particle-one-hole (1p1h) excitations and de-excitations on top of a correlated ground state. Traditionally, RPA calculations are based on a mean-field approximation of the ground state using either phenomenological interactions \cite{Kvasil2019, Tohyama2013, Reinhard1999, Guenther2014, Papakonstantinou2007} or density functionals \cite{Tselyaev2013, Gambacurta2012, Gambacurta2015}. 

However, considerable progress has been made in \textit{ab initio} nuclear theory \cite{Hergert2020}, mainly focusing on ground-state properties and low-lying excitations. These developments are based on two-nucleon (NN) and three-nucleon (3N) interactions from chiral effective field theory (EFT), see \cite{Entem_Machleidt, Huether2020, Hebeler2021_Interaction_Review, Machleidt2024_Interaction_Review}, which have already proven to yield reliable results in various \textit{ab initio} many-body methods. 
More recently, several groups have extended \textit{ab initio} approaches to the study of giant resonances, e.g., employing coupled-cluster theory combined with the Lorentz integral transform \cite{Bacca2013, Bacca2014, Miorelli2016, Miorelli2018, Bonaiti2024, Brandherm2025, Bijaya2025}, the self-consistent Green's function method \cite{Raimondi2019, Raimondi2019_2}, or the projected generator coordinate method \cite{Porro2024_1, Porro2024_2, Porro2024_3, Porro2024_4}.

In this paper we will transfer the \textit{ab initio} advances in the framework of the in-medium similarity renormalization group (IM-SRG) \cite{Hergert2016, Hergert_2016_2} to the description of collective excitations in the context of RPA. We will base the description consistently on chiral NN+3N interactions that have been applied for the description of ground-state properties and low-lying excitations in various \textit{ab initio} approaches \cite{Hagen_2014, Tichai_2020, Hergert2020}. We employ RPA-type methods to access excitations on top of the IM-SRG ground state, defining the in-medium RPA (IM-RPA) approach. In this setup, the RPA formalism retains its simplicity --- we just start from IM-SRG evolved matrix elements of the Hamiltonian and electromagnetic multipole operators.

The step towards an \textit{ab initio} description of collective excitations has important implications for the application and interpretation of RPA-type methods. We have to address the convergence of the particle-hole expansion at the heart of RPA, i.e., we have to go beyond first-order RPA built from 1p1h excitations and explore higher-order particle-hole contributions --- ideally until the particle-hole expansion converges. The next step is second-order RPA (SRPA) with two-particle-two-hole (2p2h) excitations and de-excitations included, yielding a refined description of the fine structure of giant resonances \cite{Speth_Giant_Resonances_Book}. We will demonstrate that, because of the structure of the IM-SRG-decoupled Hamiltonian, RPA and SRPA automatically reduce to the simpler Tamm-Dancoff approximations, TDA and STDA. This leads to a significant reduction of the computational cost, and thus gives access to heavier nuclei. At the same time, this trivially resolves the well-known issue of SRPA instabilities \cite{Papakonstantinou2014}. A related strategy has been pursued in TDA- and EOM-IM-SRG approaches \cite{Parzuchowski2017, Parzuchowski2017_2}, which target low-lying spectra and strengths. Here, we focus instead on strength distributions in the giant-resonance region.

From a many-body point of view, TDA and STDA are variants of particle-hole-truncated configuration interaction (CI) methods, i.e., CI(1p1h) and CI(2p2h). Therefore, instead of solving angular-momentum coupled TDA equations, we can use a general $m$-scheme CI framework to address the problem. The strength distributions can be constructed efficiently with the Lanczos strength-function method \cite{Lanczos1950, Whitehead1980, Stumpf2017}. When combining this approach with IM-SRG to the so-called IM-CI, we achieve consistent results with IM-(S)RPA. However, the $m$-scheme CI framework enables us to systematically probe the impact of higher-order particle-hole excitations. In this paper, we present for the first time strength distributions including up to four-particle-four-hole (4p4h) excitations, and discuss the convergence of strength distributions in the particle-hole expansion --- true to the spirit of an \textit{ab initio} calculation.

The paper is organized as follows: In section \ref{sec: Formalism and Implementation}, the basic ideas of the different methods will be presented, first introducing IM-SRG, then discussing (S)RPA and CI with the Lanczos strength-function method, as well as the combined versions IM-(S)RPA and IM-CI. Afterwards, in section \ref{sec: Consistent IM-(S)RPA and IM-(S)TDA}, strength distributions for the different RPA-related approaches will be compared. Section \ref{Comparison to IM-CI} then compares the IM-(S)TDA strengths to IM-CI. Then, in section \ref{sec: Benchmarking with Experimental Data}, our results will be benchmarked against experimental data.

\section{Formalism and Implementation \label{sec: Formalism and Implementation}}

We start with a discussion of the relevant components of the hybrid IM-(S)RPA and IM-CI schemes.

\subsection{Hamiltonian, Observables and Basis}
We assume a nuclear Hamiltonian $\hat{H}$ consisting of the intrinsic kinetic energy $\hat{T}_\mathrm{int}$, as well as two- and three-body interactions $\hat{V}_\mathrm{NN}$ and $\hat{V}_\mathrm{3N}$:
\begin{equation}
    \hat{H} = \hat{T}_\mathrm{int} + \hat{V}_\mathrm{NN} + \hat{V}_\mathrm{3N} {,}
\end{equation}
with the intrinsic kinetic energy operator
\begin{equation}
    \hat{T}_\mathrm{int} = \hat{T} - \hat{T}_\mathrm{cm} = \frac{1}{A} \sum_{i<j}^A \frac{(\hat{\vec{p}}_i - \hat{\vec{p}}_j)^2}{2m}
    \vspace{-0.2cm}
\end{equation}
depending only on the relative momenta $\hat{\vec{p}}_i - \hat{\vec{p}}_j$ of nucleon pairs.

Throughout this paper, we employ the non-local chiral two- plus three-nucleon interactions from \cite{Entem_Machleidt, Huether2020} with a cutoff of $500 \, \MeV$, named EMN[500]. The interactions are evolved in a free-space SRG to a flow parameter of $\alpha = 0{.}08 \, \mathrm{fm}^4$. The initial harmonic-oscillator basis is characterized by $\hbar \omega = 20 \, \mathrm{MeV}$, and we truncate the single-particle basis by $e_\mathrm{max} = 12$, $l_\mathrm{max} = 8$ and $E_\mathrm{3max} = 14$. The basis for all the following steps results from a Hartree-Fock calculation in this space.

The main focus of this paper is the calculation of transition strengths. In general, the strength of a transition from an initial state $i$ to a final state $f$ is given by
\begin{equation}
    \tilde{B}_{\sigma \lambda} (\zeta_i J_i \rightarrow \zeta_f J_f) = \frac{1}{2 J_i + 1} \, \vert \redbra{\zeta_f J_f} \hat{T}_{\sigma \lambda} \redket{\zeta_i J_i} \vert^2,
    \label{eq: Strength}
\end{equation}
where $\zeta_{i,f}$ and $J_{i,f}$ represent a set of quantum numbers and the total angular momentum characterizing the initial and final states, respectively. We are interested in the isoscalar monopole, the isovector dipole, and the isoscalar quadrupole resonances, implemented via the following operators \cite{Ring_Schuck}
\begin{equation}
\begin{split}
    \hat{T}_{\mathrm{E0}0} &= e \sum_{i=1}^A \hat{r}_i^2, \\
    \hat{T}_{\mathrm{E1\mu}}^\mathrm{IV} &= e \frac{N}{A} \sum_{i=1}^Z \hat{r}_i Y_{1\mu} (\hat{\Omega}_i) - e \frac{Z}{A} \sum_{i=1}^N \hat{r}_i Y_{1\mu} (\hat{\Omega}_i), \\
    \hat{T}_{\mathrm{E2}\mu} &= e \sum_{i=1}^A \hat{r}_i^2 Y_{2 \mu}(\hat{\Omega}_i) {.}
\end{split}
\label{eq: Transition operators}
\end{equation}
Since we will only consider transitions from ground states with vanishing total angular momentum to excited states $\omega$, we use the abbreviation $\tilde{B}_{\mathrm{E} \lambda} (E_{\omega}) \equiv \tilde{B}_{\mathrm{E} \lambda} (\zeta_G \, 0 \rightarrow \zeta_\omega \, J_\omega)$ for the transition strength. By definition, equation \eqref{eq: Strength} yields discrete strength values. For better comparability among the methods as well as to experimental data, the discrete strengths are transformed to a continuous distribution by folding with a Lorentzian function
\begin{equation}
    B_{\mathrm{E} \lambda} (E) = \frac{1}{2 \pi} \sum_\omega \tilde{B}_{\mathrm{E} \lambda} (E_\omega) \frac{\Gamma}{(E - E_\omega)^2 + \frac{\Gamma^2}{4}},
\end{equation}
where $\Gamma = 2 \MeV$ is chosen unless stated otherwise.
In addition to the strength distributions, we will discuss the centroid energies defined via
\begin{equation}
    \Bar{E} = \frac{m_1}{m_0},
\end{equation}
where $m_0$ and $m_1$ describe the moments of the strength distribution
\begin{equation}
    m_k = \sum_\omega E_{\omega}^k \, \tilde{B}_{\mathrm{E} \lambda} (E_\omega) {.}
\end{equation}

\subsection{In-Medium Similarity Renormalization Group}

The core of the different approaches to collective excitations discussed in this paper is the IM-SRG. This method has been established over the past decade as a powerful and flexible \textit{ab initio} approach to ground states and low-lying excitations. The main idea behind the IM-SRG is the decoupling of a reference state, representing the ground state of the nucleus, from all its particle-hole excitations. 

At the level of the many-body Hamiltonian, the matrix elements connecting the reference state to particle-hole excitations define the off-diagonal part $\hat{H}^\mathrm{od}$ in the decomposition 
\begin{equation}
    \hat{H} = \hat{H}^\mathrm{d} + \hat{H}^\mathrm{od} {.}
    \label{eq: Diagonal and Off-Diagonal Hamiltonian in IM-SRG}
\end{equation}
We aim to suppress the off-diagonal part through a continuous unitary transformation
\begin{equation}
    \hat{H} (s) = \hat{U}^\dagger (s) \hat{H} (0) \hat{U} (s), \quad \hat{H} (0) \equiv \hat{H},
\end{equation}
where $s$ denotes the so-called flow parameter. The great advantage of unitary transformations is that the spectrum of the Hamiltonian as well as all observables are invariant, provided the operators of observables are transformed in the same way:
\begin{equation}
    \hat{O} (s) = \hat{U}^\dagger (s) \hat{O} (0) \hat{U} (s), \quad \hat{O} (0) \equiv \hat{O} {.}
\end{equation}
In our case, this applies to the electromagnetic operators defined in equation \eqref{eq: Transition operators}.

For the present applications we use the Magnus formulation of the IM-SRG \cite{Magnus1954, Morris2015}. The unitary transformation can be expressed as an exponential
\begin{equation}
    \hat{U} ^\dagger (s) = \exp{\hat{\Omega} (s)}, \quad \hat{\Omega} (0) = 0
\end{equation}
of the Magnus operator $\hat{\Omega} (s)$. This operator is given by the IM-SRG flow equation
\begin{equation}
    \frac{\mathrm{d}}{\mathrm{d} s} \hat{\Omega} (s) = \sum_{k=0}^\infty \frac{B_k}{k!} \left[ \hat{\Omega} (s), \, \hat{\eta} (s) \right]_k,
    \label{eq: IM-SRG flow equation}
\end{equation}
using the short-hand notation for nested commutators
\begin{equation}
    \left[ \hat{X}, \, \hat{Y} \right]_k = \left[ \hat{X}, \, \left[ \hat{X}, \, \hat{Y} \right] \right]_{k-1}, \quad \left[ \hat{X}, \, \hat{Y} \right]_0 = \hat{Y} {.}
\end{equation}
$B_k$ denote the Bernoulli numbers.
In the Magnus formalism, the transformation of observables can be rewritten via the Baker-Campbell-Hausdorff (BCH) series
\begin{equation}
    \hat{O} (s) = \sum_{k=0}^\infty \frac{1}{k!} \left[ \hat{\Omega} (s), \, \hat{O} (0) \right]_k,
\end{equation}
where in our case, the operator $\hat{O} (s)$ either refers to the Hamiltonian or to the electromagnetic operators.

The generator $\hat{\eta} (s)$ in equation \eqref{eq: IM-SRG flow equation} is designed to enforce the suppression of the off-diagonal Hamiltonian. Details on the possible choices can be found, e.g., in \cite{White2002, Wegner1994, Hergert2016}. In our case, the so-called White generator was chosen. Starting from the initial Hamiltonian at $s = 0$, the flow evolution drives the suppression of the off-diagonal part with increasing flow parameter. In practice, the IM-SRG evolution is terminated at finite flow parameters defined by convergence criteria characterizing the residual off-diagonal contribution.

In this work, the initial Hamiltonian includes three-body contributions entering via the normal-ordered two-body (NO2B) approximation \cite{Roth2012, Binder2013, Hagen2007, Hergert2013}. Thus, the three-body interaction is normal-ordered with respect to a reference state and the residual normal-ordered three-body interaction is neglected. The Hamiltonian can then be expressed as
\begin{equation}
    \hat{H} = \hat{T}_\mathrm{int} + \hat{V}_\mathrm{NN} + \hat{V}_\mathrm{3N}^\mathrm{NO2B} {.}
\label{eq: Hamiltonian in NO2B Approximation}
\end{equation}
Building on this, we employ the IM-SRG(M2) \cite{Morris2015}, truncating all operators in the flow equations at the NO2B level to make the computations feasible.

\subsection{Random-Phase Approximation}
To compute transition strengths of giant resonances, the RPA serves as a standard method. Excited states $\ket{\omega}$ are built on a correlated ground state $\RPAket$
\begin{equation}
    \ket{\omega} = \hat{Q}_\omega^\dagger \RPAket
\label{eq: Definition Excitation Creation Operator - Excited State}
\end{equation}
via the so-called excitation creation operators $\hat{Q}_\omega^\dagger$. The RPA ground state represents the vacuum state with respect to all corresponding annihilators 
\begin{equation}
    \hat{Q}_\omega \RPAket = 0 \quad \forall \omega {.}
\label{eq: Definition Excitation Creation Operator - Ground State}
\end{equation}
In the standard RPA, the excitation creation operator is formulated as
\begin{equation}
    (\hat{Q}^\mathrm{RPA}_\omega)^\dagger = \sum_{p,h} \left( \Xamp \, \hat{a}_p^\dagger \hat{a}_h - \Yamp \, \hat{a}_h^\dagger \hat{a}_p \right)
\label{eq: RPA Excitation Creation Operator}
\end{equation}
with the forward amplitudes $\smash{\Xamp}$, describing particle-hole (ph) excitations, and the backward amplitudes $\smash{\Yamp}$, representing the corresponding de-excitations. The operators $\smash{\hat{a}_i^\dagger}$ and $\smash{\hat{a}_i}$ are fermionic creation and annihilation operators, where indices $i = (p, h)$ refer to particle and hole states, respectively. For the sake of clarity, we only present the uncoupled version of the formalism. In practical applications, all matrix elements are angular-momentum coupled, see e.g. \cite{Papakonstantinou2010}. Inserting the excitation creation operator into the Schrödinger equation and exploiting that the RPA ground state defines the vacuum state with respect to this operator leads to the equations of motion
\begin{equation}
     [ \hat{H}, \, \hat{Q}_\omega^\dagger ] \RPAket = \RPAenergy \hat{Q}_\omega^\dagger \RPAket
\label{eq: Equations of Motion}
\end{equation}
for different excited states $\ket{\omega}$, with the RPA excitation energies $\RPAenergy \coloneqq E_\omega - E_0$. As mentioned before, the Hamiltonian consists of contributions up to the three-body level, entering via the NO2B approximation, as defined in equation \eqref{eq: Hamiltonian in NO2B Approximation}. It can be shown that, in the simple case of RPA, this is not an approximation, but in fact, NO2B becomes exact \cite{Trippel}.

Applying a variational principle to the equations of motion \eqref{eq: Equations of Motion} yields the RPA matrix equation
\begin{equation}
    \begin{pmatrix}
        A & B \\
        - B^* & - A^*
    \end{pmatrix}
    \cdot
    \begin{pmatrix}
        X^\omega \\
        Y^\omega
    \end{pmatrix}
    =
    \RPAenergy
    \cdot
    \begin{pmatrix}
        X^\omega \\
        Y^\omega
    \end{pmatrix}
\label{eq: RPA matrix equation}
\end{equation}
with the RPA submatrices
\begin{equation}
\begin{split}
    A_{ph, p'h'} &= \HFbra \hat{a}^\dagger_h \hat{a}_p [ \hat{H}, \, \hat{a}^\dagger_{p'} \hat{a}_{h'} ] \HFket, \\
    B_{ph, p'h'} &= - \HFbra \hat{a}^\dagger_h \hat{a}_p [ \hat{H}, \hat{a}^\dagger_{h'} \hat{a}_{p'} ] \HFket {.}
\label{eq: A and B matrices in HF basis}
\end{split}
\end{equation} 
Hence, the RPA problem is converted to an eigenvalue problem, which can be solved to obtain the amplitudes $X^\omega$ and $Y^\omega$, as well as the eigenenergies $\RPAenergy$. It can be shown that the $A$ submatrix is Hermitian while the $B$ submatrix is only symmetric. Thus, the full RPA matrix is non-Hermitian, which in principle allows for complex eigensolutions. In fact, given the structure of the matrix, every eigenvector $(X^\omega, Y^\omega)$ with energy $\RPAenergy$ has a complex conjugate counterpart $(Y^{\omega*}, X^{\omega*})$ with energy $-E_{\omega}^\mathrm{RPA *}$. Thus, the eigenvalue problem yields two redundant solutions and we will only keep eigenvectors related to positive excitation energies. 

In standard RPA, the ground state is replaced by a Hartree-Fock state $\HFket$ in \eqref{eq: A and B matrices in HF basis} via the so-called quasi-boson approximation (QBA), see \cite{Ring_Schuck}. We will denote this version as HF-RPA in the following.

The simpler Tamm-Dancoff approximation (TDA) results from RPA by neglecting all backward amplitudes and thus the particle-hole de-excitations. The corresponding excitation creation operators can be written as
\begin{equation}
    (\hat{Q}^\mathrm{TDA}_\omega)^\dagger = \,\, \sum_{p,h} \Xamp \, \hat{a}_p^\dagger \hat{a}_h,
\label{eq: TDA excitation creation operator}
\end{equation}
leading to the TDA matrix equation
\begin{equation}
    A \cdot X^\omega = \TDAenergy \cdot X^\omega
\label{eq: TDA matrix equation}
\end{equation}
with the eigenenergies $\TDAenergy$. Since the non-Hermitian $B$ matrix does not appear in TDA, this equation represents a Hermitian eigenvalue problem.

Building excitations via 1p1h terms is obviously only the first step in a sequence of particle-hole truncations. The inclusion of 2p2h terms into the excitation creation operators defines the so-called second-order RPA, or SRPA,
\begin{equation}
\begin{split}
    (\hat{Q}^\mathrm{SRPA}_\omega)^\dagger & = \,\, \sum_{p,h} \left( \Xamp \, \hat{a}_p^\dagger \hat{a}_h - \Yamp \, \hat{a}_h^\dagger \hat{a}_p \right) \\
    & + \sum_{p,h,p',h'} \left( \Xcal \, \hat{a}^\dagger_p \hat{a}_h \hat{a}^\dagger_{p'} \hat{a}_{h'} - \Ycal \, \hat{a}^\dagger_h \hat{a}_p \hat{a}^\dagger_{h'} \hat{a}_{p'} \right) {.}
\end{split}
\label{eq: SRPA excitation creation operator}
\end{equation}
The first sum is identical to the RPA excitation creation operator and therefore describes 1p1h excitations and de-excitations, while the other sum represents 2p2h excitations and de-excitations with the corresponding amplitudes $\smash{\Xcal}$ and $\smash{\Ycal}$. A similar derivation as for RPA leads to the SRPA matrix equation
\begin{equation}
    \begin{pmatrix}
        A_{11} & A_{12} & B_{11} & 0 \\
        A_{21} & A_{22} & 0 & 0 \\
        - B^*_{11} & 0 & - A^*_{11} & - A^*_{12} \\
        0 & 0 & - A^*_{21} & - A^*_{22}
    \end{pmatrix}
    \cdot
    \begin{pmatrix}
        X^\omega \\
        \mathcal{X}^\omega \\
        Y^\omega \\
        \mathcal{Y}^\omega
    \end{pmatrix}
    =
    \SRPAenergy
    \cdot
    \begin{pmatrix}
    X^\omega \\
    \mathcal{X}^\omega \\
    Y^\omega \\
    \mathcal{Y}^\omega
\end{pmatrix}
\label{eq: SRPA matrix equation}
\end{equation}
with the SRPA energies $\SRPAenergy$. Here, the submatrices $A_{11}$ and $B_{11}$ are the $A$ and $B$ matrices of the RPA matrix equation \eqref{eq: RPA matrix equation}, and thus describe 1p1h contributions. The submatrix $A_{12}$ represents the coupling between 1p1h and 2p2h states, while $A_{22}$ refers to the coupling among 2p2h states. The explicit representations of all submatrices can be found in \cite{Papakonstantinou2010}. 

Similar to the RPA, the SRPA can be simplified to the second-order Tamm-Dancoff approximation (STDA) by neglecting 1p1h as well as 2p2h de-excitations. Since the eigenvalue problem becomes Hermitian and its dimension decreases compared to the SRPA, the STDA is computationally much simpler, which will become important later.

\subsection{Consistent In-Medium (S)RPA}

The main idea of IM-(S)RPA is that, prior to (S)RPA calculations, operators are evolved in the IM-SRG. In an earlier approach, only the Hamiltonian was transformed \cite{Trippel}. In this paper, we present a consistent formulation, where the electromagnetic operators are evolved as well. Since they are generally non-scalar operators, their transformation is computationally the most demanding step in the IM-SRG framework.

As explained before, for the standard (S)RPA, the ground state is approximated by an HF state within the QBA. This replacement is traditionally justified by a random-phase argument, giving rise to the name of the method. When performing an IM-SRG before the (S)RPA calculations, the ground state is decoupled from all its particle-hole excitations. Thus, correlations are already addressed in the IM-SRG, and the IM-(S)RPA ground state naturally reduces to a single Slater determinant with the lowest orbitals occupied, similar to an HF state. In this case, equation \eqref{eq: Definition Excitation Creation Operator - Ground State} is fulfilled for a single Slater determinant, and the QBA becomes obsolete. Thus, the IM-(S)RPA retains the simplicity of the HF-based approach, while, at the same time, resulting in an improved treatment of the correlations. 

A generalization of equation \eqref{eq: A and B matrices in HF basis} to an arbitrary single Slater determinant reference state $\SDket$ can be achieved via
\begin{equation}
\begin{split}
    A_{ph, p'h'} &= \SDbra \hat{a}^\dagger_h \hat{a}_p [ \hat{H}, \, \hat{a}^\dagger_{p'} \hat{a}_{h'} ] \SDket, \\
    B_{ph, p'h'} &= - \SDbra \hat{a}^\dagger_h \hat{a}_p [ \hat{H}, \hat{a}^\dagger_{h'} \hat{a}_{p'} ] \SDket {.}
\label{eq: A and B matrices in general SD basis}
\end{split}
\end{equation}
Inserting the one- and two-body parts of the IM-SRG evolved Hamiltonian, $\smash{\hat{H}^{[1]}}$ and $\smash{\hat{H}^{[2]}}$, further simplifies these matrix elements to
\begin{equation}
\begin{split}
    A_{ph, p'h'} &= \epsilon_{pp'} \delta_{hh'} - \epsilon_{hh'} \delta_{pp'} + \bra{\smash{ph'}} \smash{\hat{H}^{[2]}} \ket{\smash{hp'}}, \\
    B_{ph, p'h'} &= \bra{\smash{pp'}} \smash{\hat{H}^{[2]}} \ket{\smash{hh'}}
\label{eq: general A and B matrix}
\end{split}
\end{equation}
with
\begin{equation}
    \epsilon_{ii'} = \bra{\smash{i}} \smash{\hat{H}^{[1]}} \ket{\smash{i'}} + \sum_h \bra{\smash{ih}} \smash{\hat{H}^{[2]}} \ket{\smash{i'h}},
    \label{eq: epsilon_ii'}
\end{equation}
see \cite{Trippel}. Compared to standard RPA, for this case the expression for $\smash{\epsilon_{ii'}}$ contains off-diagonal contributions. In the HF-based approach, equation \eqref{eq: epsilon_ii'} simply reduces to the single-particle energies $\smash{\epsilon_i}$. The SRPA matrix equation can be generalized similarly.

Since the initial Hamiltonian $\smash{\hat{H} (0)}$, used in standard RPA, is represented by an effective two-body operator in the NO2B approximation, it connects the ground state with states containing up to 2p2h excitations. As already mentioned, the IM-SRG decouples the ground state from all its particle-hole excitations, i.e., the evolution suppresses the off-diagonal part of the Hamiltonian. Matrix elements like $\bra{\smash{pp'}} \smash{\hat{H}^{[2]}} \ket{\smash{hh'}}$ belong to the off-diagonal part and vanish once the decoupling has been achieved. Thus, the $B$ matrix in \eqref{eq: general A and B matrix} vanishes in IM-RPA.

As a result, the RPA matrix is block-diagonal and the RPA matrix equation \eqref{eq: RPA matrix equation} reduces to the TDA matrix equation \eqref{eq: TDA matrix equation}. Likewise, the SRPA matrix equation reduces to the STDA matrix equation. This reduction from RPA to TDA directly corresponds to the earlier discussion on the ground state of the IM-SRG decoupled Hamiltonian, which, by construction, is a single reference determinant, fulfilling equation \eqref{eq: Definition Excitation Creation Operator - Ground State} with vanishing backward amplitudes $Y^{\omega}$. The reduction to TDA is also a great computational advantage --- it is sufficient to perform the (S)TDA calculation based on a Hermitian eigenvalue problem, instead of the more elaborate (S)RPA. We will come back to this point later.

\subsection{In-Medium Configuration Interaction}

Another interesting consequence of the reduction of RPA in connection with an IM-SRG-decoupled Hamiltonian is the relation to general CI methods. Formally, TDA and STDA are equivalent to CI calculations in a 1p1h or 2p2h truncated model space, respectively. However, there are computational differences that offer several interesting opportunities. 

The foundation of CI is the expansion of the Hamiltonian eigenstates in a basis of $A$-body Slater determinants $\ket{\smash{\Phi_j}}$:
\begin{equation}
    \ket{\Psi_n} = \sum_j C_j^{(n)} \ket{\smash{\Phi_j}} {.}
    \label{eq: CI eigenstates expansion}
\end{equation}
The states $\ket{\smash{\Phi_j}}$ are built from single-particle states, e.g., of the harmonic oscillator, Hartree-Fock or natural orbital basis \cite{Tichai2019}. Inserting expression \eqref{eq: CI eigenstates expansion} into the stationary Schrödinger equation leads to
\begin{equation}
    \sum_j \bra{\Phi_i} \hat{H} \ket{\smash{\Phi_j}} \braket{\smash{\Phi_j}}{\Psi_n} = E_n \braket{\Phi_i}{\Psi_n},
\end{equation}
describing a matrix eigenvalue problem which can be solved numerically, yielding the Hamiltonian eigenstates and eigenvalues. The Slater determinant basis has to be truncated to define a finite-dimensional model space, and one option is the particle-hole truncation, defining, e.g., CI(1p1h) or CI(2p2h). 

Since we are interested in excited states and transition matrix elements, we might naively attempt to solve the eigenvalue problem for many excited states and compute the transition matrix elements based on the eigenvectors in a post-processing step. Luckily, there is an elegant and computationally efficient alternative --- the Lanczos strength-function method, first introduced by \cite{Whitehead1980}. As the name suggests, it is based on the Lanczos algorithm \cite{Lanczos1950}, which is extensively used to solve eigenvalue problems of sparse Hermitian matrices. The Lanczos method aims at constructing an orthonormal basis $V_p = (\Vec{v}_1, \Vec{v}_2, ..., \Vec{v}_p)$ in which a Hermitian matrix $A$ becomes tridiagonal. This can be realized via a recursive formulation of the Lanczos vectors $\Vec{v}_i$
\begin{equation}
    \Vec{v}_{i+1} = \frac{1}{\beta_i} (A \Vec{v}_i - \beta_{i-1} \Vec{v}_{i-1} - \alpha_i \Vec{v}_i)
\end{equation}
throughout $p$ iteration steps, with
\begin{equation}
\begin{split}
    \alpha_i &= \vec{v}_i^T A \vec{v}_i, \\
    \beta_i &= \norm{A \vec{v}_i - \beta_{i-1} \vec{v}_{i-1} - \alpha_i \vec{v}_i} {.}
\end{split}
\end{equation}
To start the iteration, the pivot vector $\vec{v}_1$ can be chosen arbitrarily. The tridiagonal matrix $T_p$ can then be expressed as
\begin{equation}
T_p = \begin{pmatrix}
        \alpha_1 & \beta_1 & 0 & \ldots & 0 & \\
        \beta_1 & \alpha_2 & \beta_2 & \ddots & \vdots \\
        0 & \ddots & \ddots & \ddots & 0 \\
        \vdots & \ddots & \beta_{p-2} & \ddots & \beta_{p-1} \\
        0 & \dots & 0 & \beta_{p-1} & \alpha_p
      \end{pmatrix} {.}
\end{equation}
At the heart of the Lanczos strength-function method is the specific choice of the pivot vector $\ket{v_1}$ as
\begin{equation}
    \ket{v_1} = \frac{1}{\sqrt{S}} \, \hat{T}_{\mathrm{E} \lambda} \ket{\Psi_0}, \quad S = \bra{\Psi_0} \hat{T}_{\mathrm{E} \lambda}^\dagger \hat{T}_{\mathrm{E} \lambda} \ket{\Psi_0},
    \label{eq: Pivot Vector}
\end{equation}
where  $\hat{T}_{\mathrm{E} \lambda}$ represents the electric multipole operator, and $\ket{\Psi_0}$ describes the ground state, which, in our case, is determined by a preceding CI calculation. The normalization factor $S$ is given by the total transition strength, see equation \eqref{eq: Strength}. Applying the Lanczos algorithm, the Hamiltonian matrix is then reduced to a tridiagonal form. Further diagonalization yields eigenvalues $\smash{\Tilde{E}_n}$ and coefficients $\smash{\Tilde{C}_j^{(n)}}$ related to the eigenvectors of the tridiagonal matrix. Approximations of the Hamiltonian eigenstates are obtained by
\begin{equation}
    \ket{\smash{\Tilde{\Psi}}_n} = \sum_{j=1}^p \Tilde{C}_j^{(n)} \ket{\smash{v_j}} {.}
\end{equation}

At this point, the specific choice of the pivot vector in equation \eqref{eq: Pivot Vector} is important --- it is constructed such that the first coefficient directly provides the transition matrix element
\begin{equation}
    \Tilde{C}_1^{(n)} = \braket{\smash{\Tilde{\Psi}_n}}{v_1} = \frac{1}{\sqrt{S}} \bra{\smash{\tilde{\Psi}_n}} \hat{T}_{\mathrm{E} \lambda} \ket{\Psi_0} {.}
\end{equation}
Thus, we can extract the corresponding transition strengths \eqref{eq: Strength} without any additional computation. 

The numerical implementation of a CI calculation in the Slater determinant basis, a so-called $m$-scheme calculation, is very flexible regarding the model-space truncation. In particular, excitations beyond 2p2h can be included without changing the algorithm --- the only limiting factor is the model-space dimension. In contrast, (S)RPA and (S)TDA use an angular-momentum-coupled formulation, which requires a re-derivation and re-implementation of the underlying equations when increasing the particle-hole rank. Therefore, the CI formulation allows for a systematic study of the particle-hole convergence beyond the 2p2h order. If the $m$-scheme dimension of the problem becomes too computationally demanding, the so-called importance truncation (IT) will be applied. 
The idea of IT is based on the fact that the contributions of many basis determinants to the ground state are very small \cite{Roth2009}. Using a perturbative measure for the importance of individual basis states, we can discard irrelevant basis states with an importance measure below a threshold $\kappa_\mathrm{min}$. Only states with significant contributions are then used to solve the eigenvalue problem. 

\begin{figure*}[t]
  \centering
  \begin{minipage}{0.33\textwidth}
    \centering
    \includegraphics[width=\linewidth]{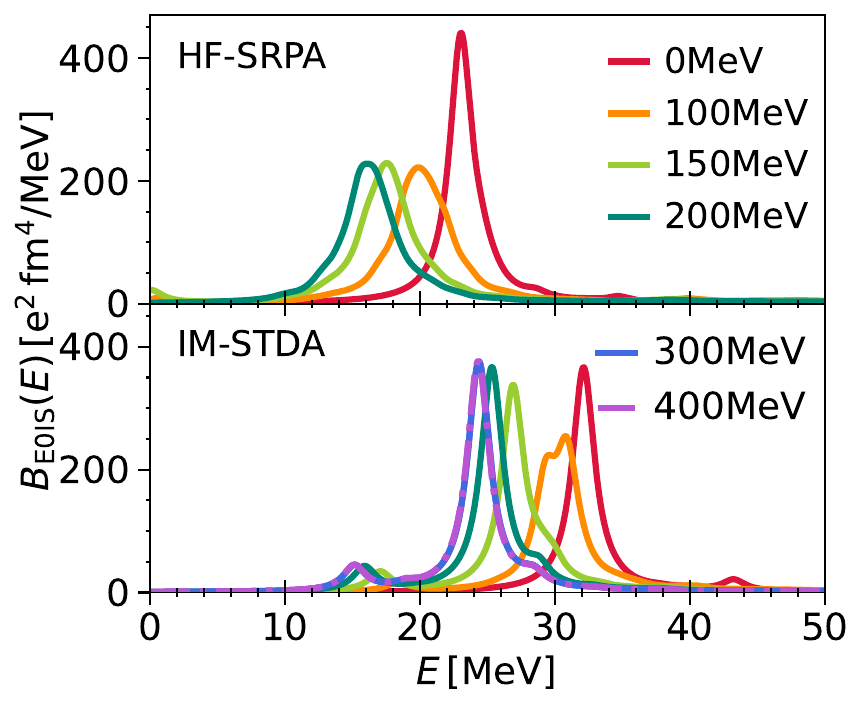}
  \end{minipage}
  \hspace{-0.01\linewidth}
  \begin{minipage}{0.33\textwidth}
    \centering
    \includegraphics[width=\linewidth]{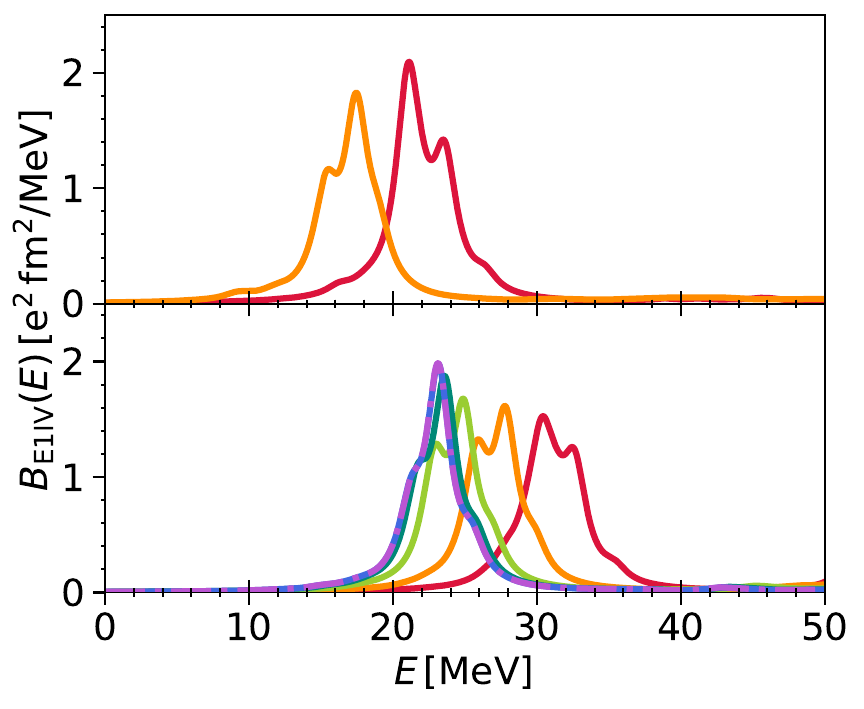}
  \end{minipage}
  \hspace{-0.01\linewidth}
  \begin{minipage}{0.33\textwidth}
    \centering
    \includegraphics[width=\linewidth]{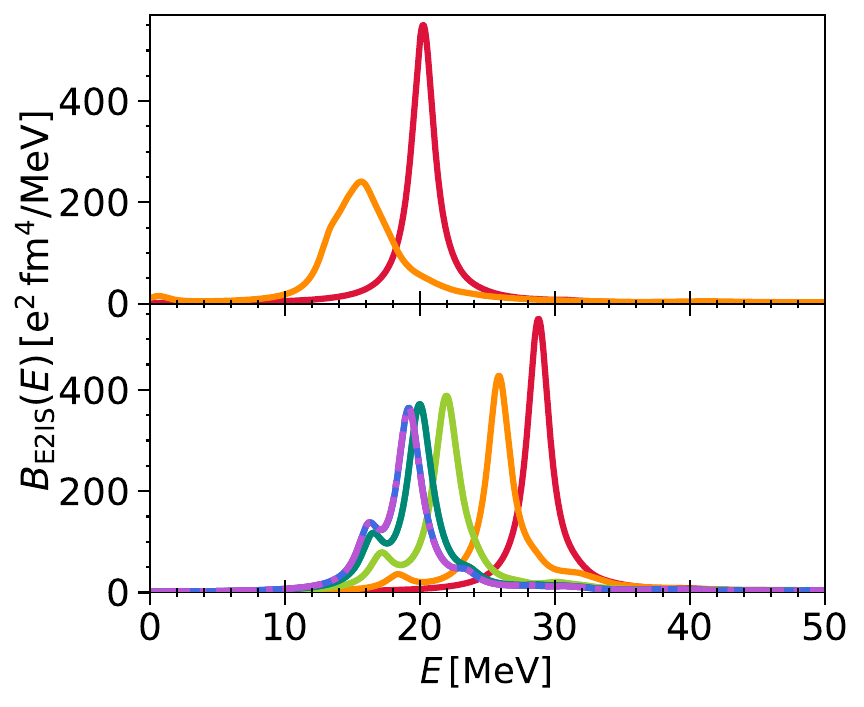}
  \end{minipage}
  \caption{Convergence of strength distributions in HF-SRPA and IM-STDA with respect to the truncation of the 2p2h model space. The isoscalar monopole (left), the isovector dipole (center) and the isoscalar quadrupole (right) resonances are displayed for the nucleus $\nucl{Ca}{40}$. We present truncations of $\twophenergy = 0$, $100$, $150$, $200$, $300$ and $400 \MeV$.}
  \label{fig: Eph2Max for Ca40}
\end{figure*}

We use the CI framework with the same IM-SRG evolved Hamiltonian and electromagnetic operators as the RPA methods. As already discussed, in this setting IM-RPA is equivalent to IM-TDA and IM-CI(1p1h), and IM-SRPA is equivalent to IM-STDA and IM-CI(2p2h). We will demonstrate this equivalence numerically in the next section. The added value of the IM-CI approach is that we can extend the calculations to 3p3h and 4p4h and thus address the particle-hole convergence explicitly.

There is another important advantage of the IM-CI approach --- it can be generalized directly to transition strengths of open-shell nuclei by applying a multi-reference version of IM-SRG instead of the single-reference version \cite{Gebrerufael2017}. This will be the topic of future investigations.

\section{Benchmark of IM-SRPA and IM-STDA \label{sec: Consistent IM-(S)RPA and IM-(S)TDA}}

\subsection{Convergence of SRPA Strengths}

We start with a numerical investigation of IM-SRPA and IM-STDA, as well as a comparison of HF-RPA and HF-SRPA. 
Because the 2p2h model space is considerably larger than the 1p1h model space, SRPA calculations require a truncation of the former, which is realized in terms of the 2p2h excitation energy:
\begin{equation}
    \epsilon_{p_1} - \epsilon_{h_1} + \epsilon_{p_2} - \epsilon_{h_2} \leq \twophenergy {.}
\end{equation}
Here, $\epsilon_{p_{1,2}}$ and $\epsilon_{h_{1,2}}$ represent the single-particle energies of particles and holes, respectively. For $\twophenergy = 0 \MeV$, SRPA reduces to RPA. The truncation must be chosen sufficiently large to ensure convergence of the results, such that the choice of a larger cutoff does not generate any notable changes in the strength distributions. 

For heavier nuclei and higher multipolarity excitation modes, the 2p2h dimensions grow and we have to restrict the full eigenvalue solution to smaller cutoffs. For example, for the nucleus $\nucl{O}{16}$, a choice of $\twophenergynum{200}$ is computationally feasible for the monopole, the dipole, and the quadrupole mode. In this case, the numbers of eigenvalues range from around $10 \, 000$ for the monopole to around $50 \, 000$ for the quadrupole mode. In contrast, for $\nucl{Ca}{40}$, we find more than $60 \, 000$ eigenvalues already for the monopole mode using the same truncation. For dipole and quadrupole, the basis dimensions are around $150 \, 000$ and $230 \, 000$, respectively, which is computationally difficult for a full solution of the eigenvalue problem. 

An alternative is provided by iterative Krylov-space solvers, e.g., the Arnoldi iteration method implemented in the ARPACK library \cite{ARPACK}, which targets only the smallest $k$ positive eigenvalues. However, for SRPA, we observe that several of the eigenvalues are missing when compared to the direct solution of the non-Hermitian eigenvalue problem. For some cases, this considerably affects the results if the absent eigenvalues correspond to sizable strength contributions. This is a known limitation of Krylov eigensolvers and it is difficult to control this problem robustly. Therefore, we stick to the direct solvers for SRPA in truncated 2p2h model spaces. 

Figure \ref{fig: Eph2Max for Ca40} presents strength distributions for different $\twophenergy$ truncations. The upper panels show HF-SRPA distributions for the isoscalar monopole (left), the isovector dipole (center) and the isoscalar quadrupole mode (right) of $\nucl{Ca}{40}$. The larger the 2p2h model space becomes, the more the strength distributions are shifted to lower energies. As expected, this shift becomes smaller for larger 2p2h truncations. However, since the monopole mode can only be calculated up to $\twophenergynum{200}$, and higher excitation modes must be truncated at $\twophenergynum{100}$ for this nucleus, the distributions are clearly not converged.

By using an IM-SRG-decoupled Hamiltonian and reducing SRPA to STDA as discussed before, the dimension of the STDA matrix reduces to half of the SRPA matrix dimension. Additionally, the non-Hermitian SRPA eigenvalue problem becomes Hermitian, and Krylov eigensolvers are more robust in finding all eigenvalues at the lower end of the spectrum. Therefore, IM-STDA is able to provide converged results for heavier nuclei and higher excitation modes. For example, the lower panels in figure \ref{fig: Eph2Max for Ca40} show the monopole, dipole and quadrupole modes in $\nucl{Ca}{40}$ for IM-STDA. In this case, even truncations as high as $\twophenergynum{400}$ become feasible for all excitation modes. Moreover, no differences appear between the strength distributions for $\twophenergynum{300}$ and $\twophenergynum{400}$. Thus, we can safely assume that the strengths are converged for $\twophenergynum{300}$. For lighter nuclei like $\nucl{O}{16}$, the results are already converged at smaller truncations around $\twophenergynum{200}$. 

\subsection{Method Comparison}

\begin{figure}[t]
  \centering
  \hspace{-0.5cm}
  \begin{minipage}{0.45\textwidth}
    \centering
    \includegraphics[width=\linewidth]{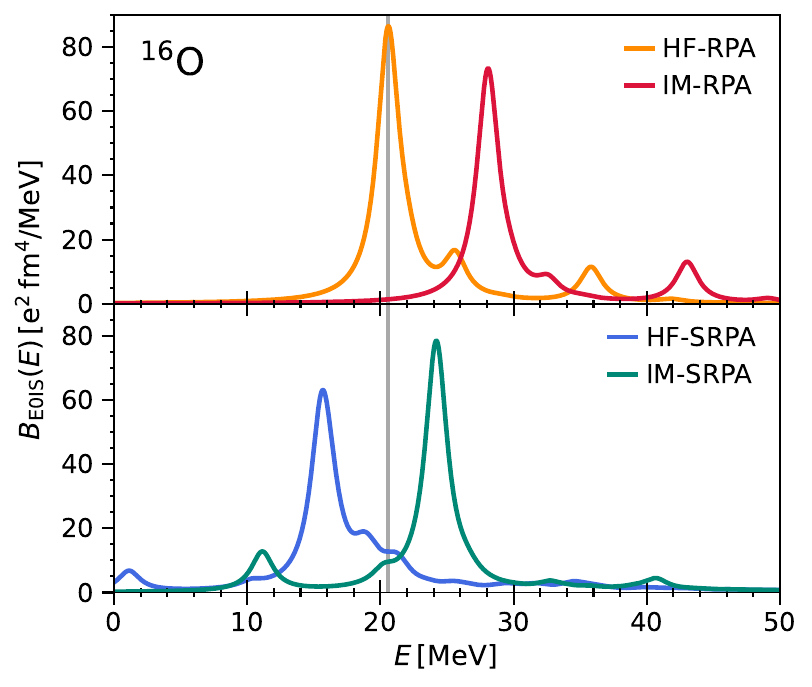}
  \end{minipage}
  \caption{Impact of IM-SRG on (S)RPA strength distributions for the isoscalar monopole resonance in $\nucl{O}{16}$. We display HF-RPA together with IM-RPA in the upper panel, and HF-SRPA compared to IM-SRPA in the lower panel. The gray vertical line represents the position of the maximum of the HF-RPA strengths. For the SRPA calculations, a 2p2h model space truncation of $\twophenergynum{200}$ was chosen. }
  \label{fig: HF-(S)RPA vs. IM-(S)RPA for O16}
\end{figure}

\begin{figure}[t]
  \centering
  \hspace{-0.5cm}
  \begin{minipage}{0.45\textwidth}
    \centering
    \includegraphics[width=\linewidth]{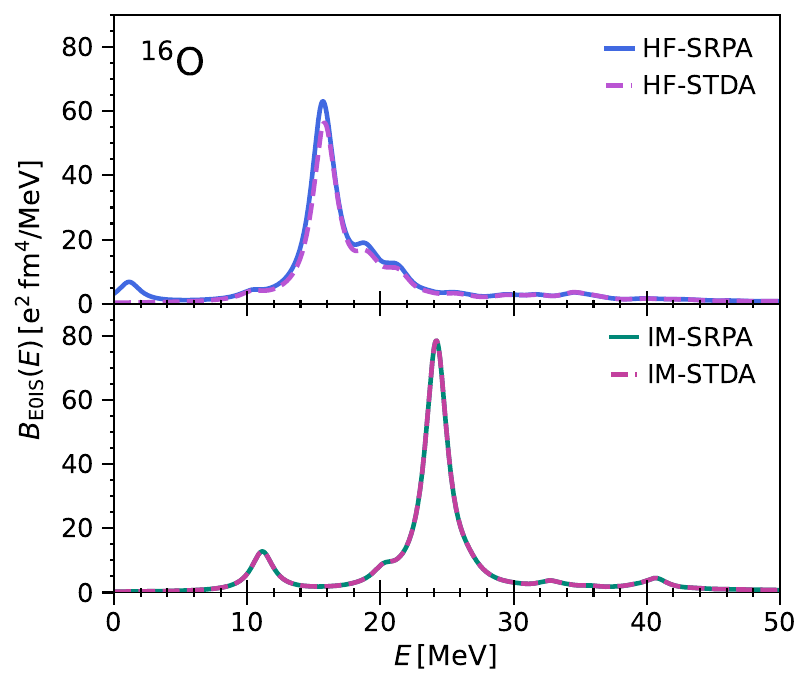}
  \end{minipage}
  \caption{Impact of the ground-state correlations on the strength distributions. The upper panel compares HF-SRPA to HF-STDA, the lower panel IM-SRPA to IM-STDA for the isoscalar monopole resonance in $\nucl{O}{16}$. For the SRPA and STDA calculations, a 2p2h model space truncation of $\twophenergynum{200}$ was chosen.}
  \label{fig: HF-SRPA vs. HF-STDA and IM-SRPA vs. IM-STDA}
\end{figure}

We can now compare the (S)RPA and (S)TDA calculations with IM-SRG-evolved matrix elements to the standard HF-based matrix elements. Figure \ref{fig: HF-(S)RPA vs. IM-(S)RPA for O16} displays transition strengths for the nucleus $\nucl{O}{16}$, comparing HF-RPA to IM-RPA in the upper panel, and HF-SRPA to IM-SRPA in the lower panel. Because the observed behavior is comparable for all electromagnetic modes considered here, only the isoscalar monopole resonance is shown for brevity. Since HF-RPA is the standard approach, a gray vertical line marks the maximum of its strength distribution to allow for a better comparability to the other methods. For SRPA, a 2p2h model space truncation of $\twophenergynum{200}$ was chosen, as the strength distributions are converged at this truncation for $\nucl{O}{16}$.

\begin{figure*}[t]
  \centering
  \begin{minipage}{0.33\textwidth}
    \centering
    \includegraphics[width=\linewidth]{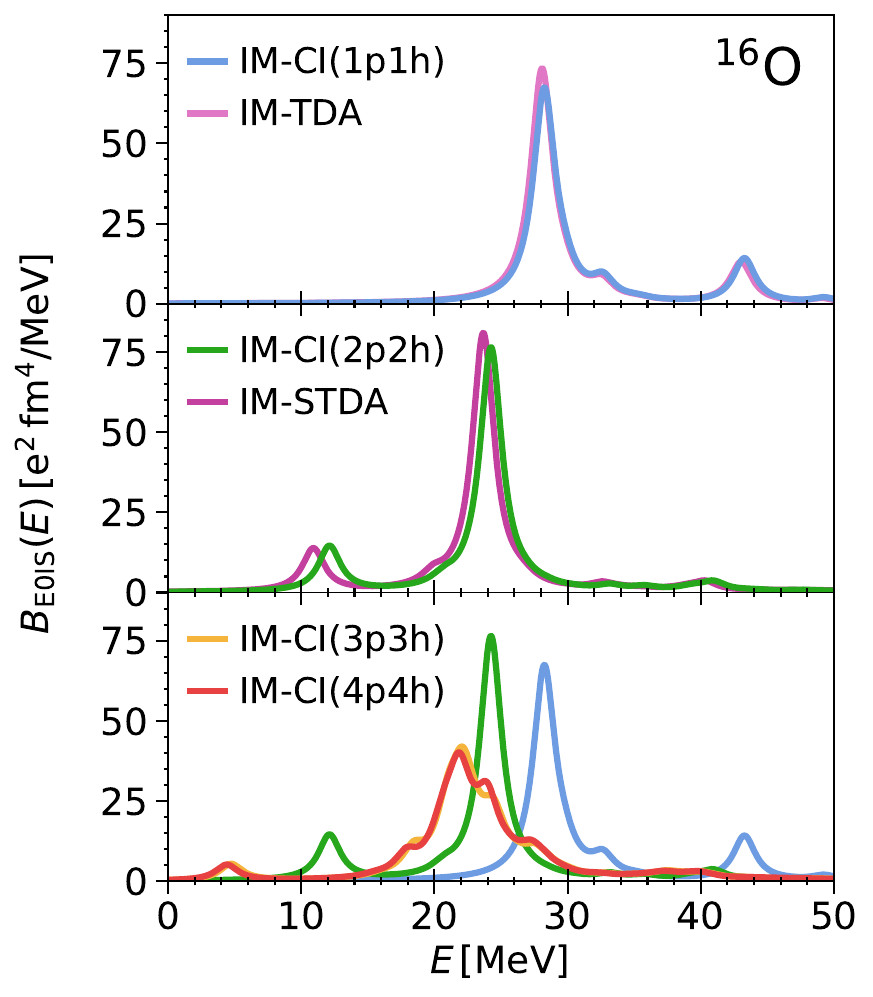}
  \end{minipage}
  \hspace{-0.01\linewidth}
  \begin{minipage}{0.33\textwidth}
    \centering
    \includegraphics[width=\linewidth]{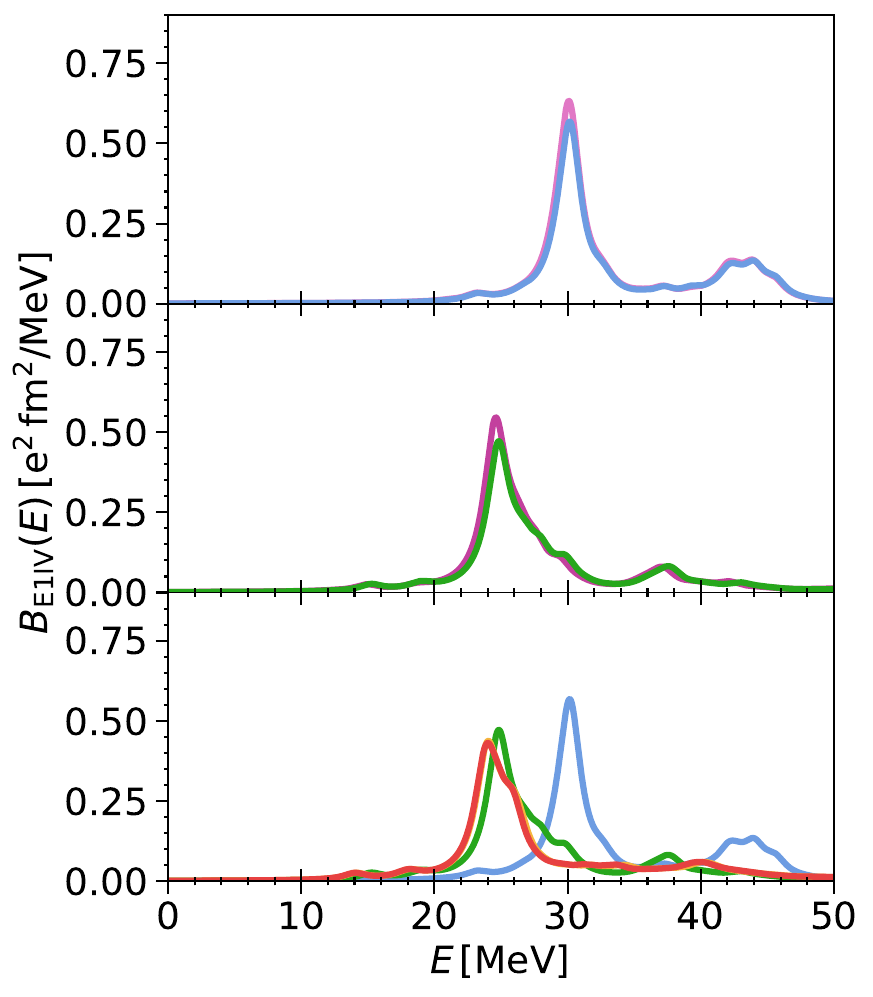}
  \end{minipage}
  \hspace{-0.01\linewidth}
  \begin{minipage}{0.33\textwidth}
    \centering
    \includegraphics[width=\linewidth]{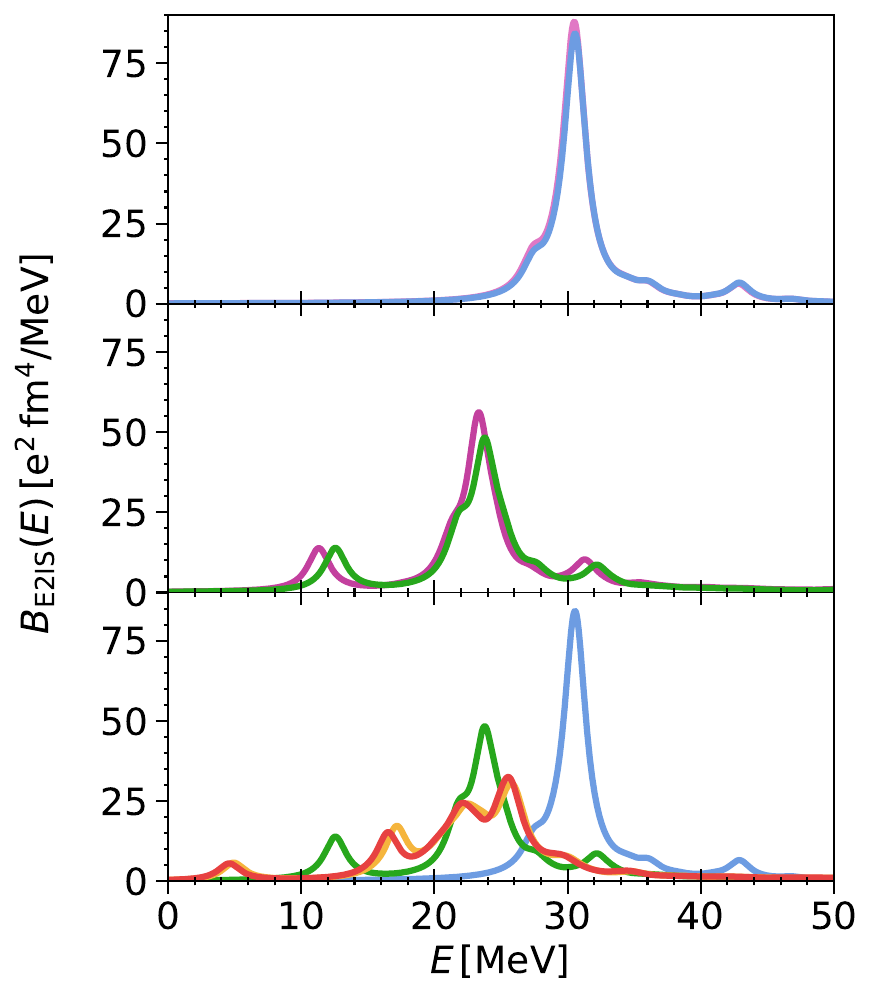}
  \end{minipage}
  \caption{Comparison of IM-CI to IM-(S)TDA strength distributions. The upper panels show IM-CI(1p1h) compared to IM-TDA, the center displays IM-CI(2p2h) compared to IM-STDA, and the lower panels present IM-CI including up to 4p4h contributions. We present the isoscalar monopole (left), the isovector dipole (center), and the isoscalar quadrupole (right) resonances for the nucleus $\nucl{O}{16}$.}
  \label{fig: IM-CI vs. IM-(S)TDA}
\end{figure*}

The use of IM-SRG-evolved operators in RPA results in a considerable shift toward higher energies compared to HF-RPA. This is related to the fact that IM-SRG is designed to selectively decouple the ground state. Throughout an evolution, the ground-state energy is lowered with respect to the HF ground state, whereas the energies of excited states are not lowered to the same extent. Thus, the excitation energies increase in the case of IM-RPA, which is directly reflected in the shift. 

Taking 2p2h excitations and de-excitations into account at the level of SRPA causes a downward shift of the strengths, which has already been observed in previous works \cite{Papakonstantinou2010}. This is noticeable when comparing HF-RPA to HF-SRPA, as well as IM-RPA to IM-SRPA. For the HF-based approach, the shift can lead to imaginary eigenenergies --- this behavior is often referred to as SRPA instabilities \cite{Papakonstantinou2014}. These instabilities result from using the HF ground state in the QBA. For RPA, Brillouin's theorem guarantees that 1p1h excitations do not connect to the HF ground state. However, SRPA also includes 2p2h excitations which would also contribute to the ground state and lower its energy -- this effect is not accounted for in the QBA. 

Implementing the IM-SRG into the SRPA calculations remedies the instabilities, because in this case, all particle-hole excitations, including 2p2h, are decoupled from the ground state. Therefore, no unphysical eigenenergies appear with IM-SRG decoupled Hamiltonians. The strength distributions still shift to lower energies due to the improved description of correlations in the excited states.

In figure \ref{fig: HF-SRPA vs. HF-STDA and IM-SRPA vs. IM-STDA}, the impact of the de-excitations on the strength distributions is shown for the HF-based as well as for the IM-based approaches. Again, we only present the isoscalar monopole resonance, but the findings also apply to other excitation modes. In the upper panel, HF-SRPA is compared to HF-STDA. The differences between the two methods are small but visible, i.e., de-excitations contribute to the transition strengths. As explained previously, with the IM-SRG, correlations are treated before entering the SRPA. As a result, the matrix elements contributing to the $B$ matrix are suppressed and IM-SRPA reduces to IM-STDA. The example presented in the lower panel of figure \ref{fig: HF-SRPA vs. HF-STDA and IM-SRPA vs. IM-STDA} for the isoscalar monopole resonance shows identical strength distributions, and numerically confirms the reduction from  IM-SRPA to IM-STDA. The same behavior is observed for all other modes and for the reductions from IM-RPA to IM-TDA.

\section{Comparison to IM-CI \label{Comparison to IM-CI}}

In a next step, we connect IM-(S)TDA to IM-CI. As discussed earlier, the model space in those approaches is compatible; however, the implementation differs. While RPA- and TDA-type approaches use an angular-momentum-coupled form of the equations of motion, CI is formulated as an $m$-scheme diagonalization of the Hamiltonian. This allows for an easy extension of IM-CI to higher particle-hole ranks to analyze the convergence behavior.

Figure \ref{fig: IM-CI vs. IM-(S)TDA} displays a comparison of IM-(S)TDA and IM-CI for the isoscalar monopole, the isovector dipole and the isoscalar quadrupole resonances in $\nucl{O}{16}$. The top row shows the 1p1h channel, i.e., IM-TDA together with IM-CI(1p1h). For all modes, the strength distributions of both methods are almost identical, only slight deviations in the peak height are visible. The middle row depicts strengths for IM-STDA compared to IM-CI(2p2h). The main resonances are again strikingly similar for all modes. For the low-lying peaks, observed in the two isoscalar modes, a small shift appears. For all cases, the corresponding eigenenergies for IM-STDA are slightly shifted downward compared to IM-CI(2p2h). This also holds for IM-TDA and IM-CI(1p1h), but the effect is considerably smaller.

These deviations result from differences in the formal setup of the two approaches. In (S)TDA the ground state is hard-wired to be a single Slater determinant, while CI allows for superpositions of Slater determinants also for the ground state. Using an IM-SRG evolved Hamiltonian, the ground state reduces to a single determinant only in the limit of perfect decoupling --- in a numerical setting, small off-diagonal terms will always remain. In an actual IM-CI(2p2h) calculation for $\nucl{O}{16}$, we obtain a ground state with $0.53\%$ and $0.30\%$ admixture of 1p1h and 2p2h configurations, respectively. Thus, the ground state in IM-(S)TDA and IM-CI is slightly different. 

The CI-based approach has an important advantage --- it can be readily extended to higher particle-hole ranks, e.g., 3p3h or 4p4h, allowing for an explicit study of the convergence behavior of the strength distributions. Going to higher-order RPA or TDA would imply a lengthy derivation and implementation of coupled multi-particle-multi-hole terms. In CI, the extension of the $m$-scheme basis is trivial and we only need to deal with the increased model-space dimension. To keep the computational cost manageable, we employ an importance truncation for configurations beyond 2p2h \cite{Roth2009}. Using a sequential breeding approach, we start from a full 2p2h model space and retain only those 3p3h or 4p4h configurations with importance measures above the threshold $\kappa_\mathrm{min} = 4 \cdot 10^{-5}$. We have checked that the resulting strength distributions are stable under variation of the threshold. For more details on the importance-truncated CI, see Ref. \cite{Roth2009}.

In the bottom row of figure \ref{fig: IM-CI vs. IM-(S)TDA}, transition strengths for IM-CI including up to 4p4h excitations are presented for $\nucl{O}{16}$. Starting with the isoscalar monopole resonance on the left-hand side, we observe that including 3p3h contributions results in a slight shift to smaller energies and a weakening of the main peak, with additional small bumps appearing. Adding 4p4h excitations does not cause significant changes in the transition strengths. For the isoscalar quadrupole mode on the right-hand side, we again find a modification in the structure of the strength distribution when including 3p3h on top of 2p2h contributions, with the main peak splitting into several bumps. Again, incorporating 4p4h excitations does not lead to significant changes. For the isovector dipole mode, the inclusion of 3p3h excitations only leads to a slight shift towards lower energies, while 4p4h configurations leave the strength distribution practically unchanged. Thus, for all cases, 3p3h excitations should be taken into account, but 4p4h configurations have no significant effect anymore --- the strength distributions are converged.

\begin{figure*}[t]
  \centering
  \begin{minipage}{0.33\textwidth}
    \centering
    \includegraphics[width=\linewidth]{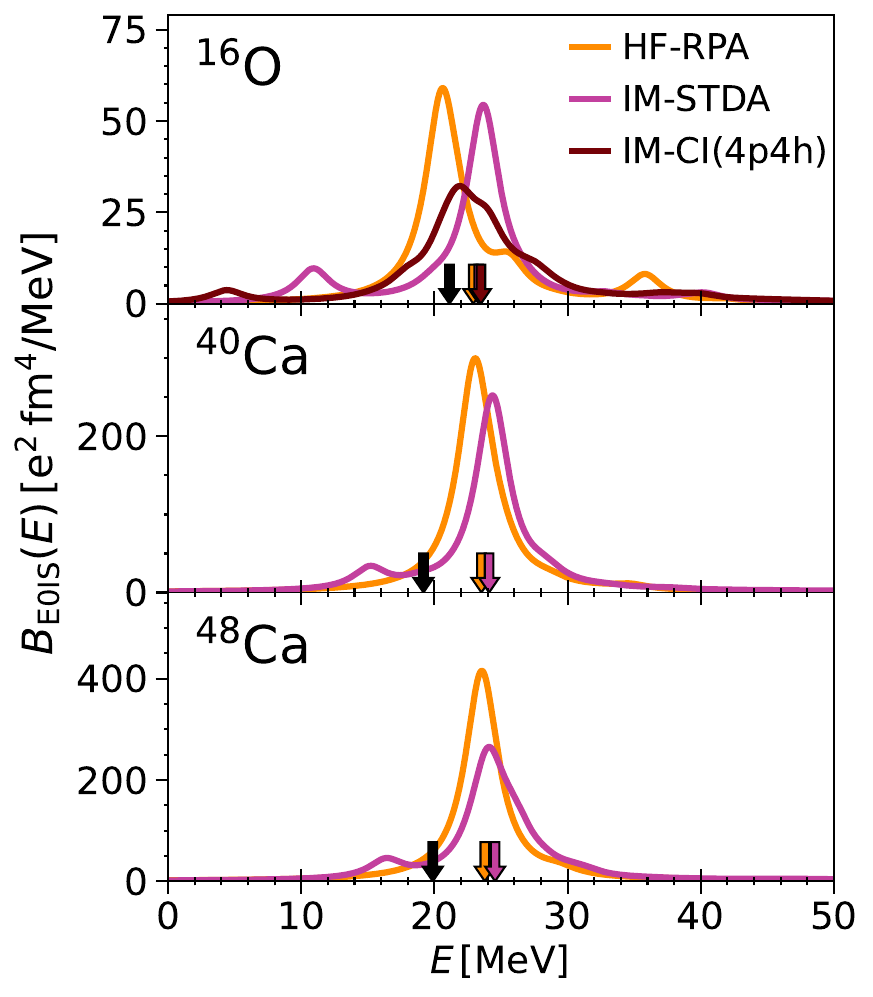}
  \end{minipage}
  \hspace{-0.01\linewidth}
  \begin{minipage}{0.33\textwidth}
    \centering
    \includegraphics[width=\linewidth]{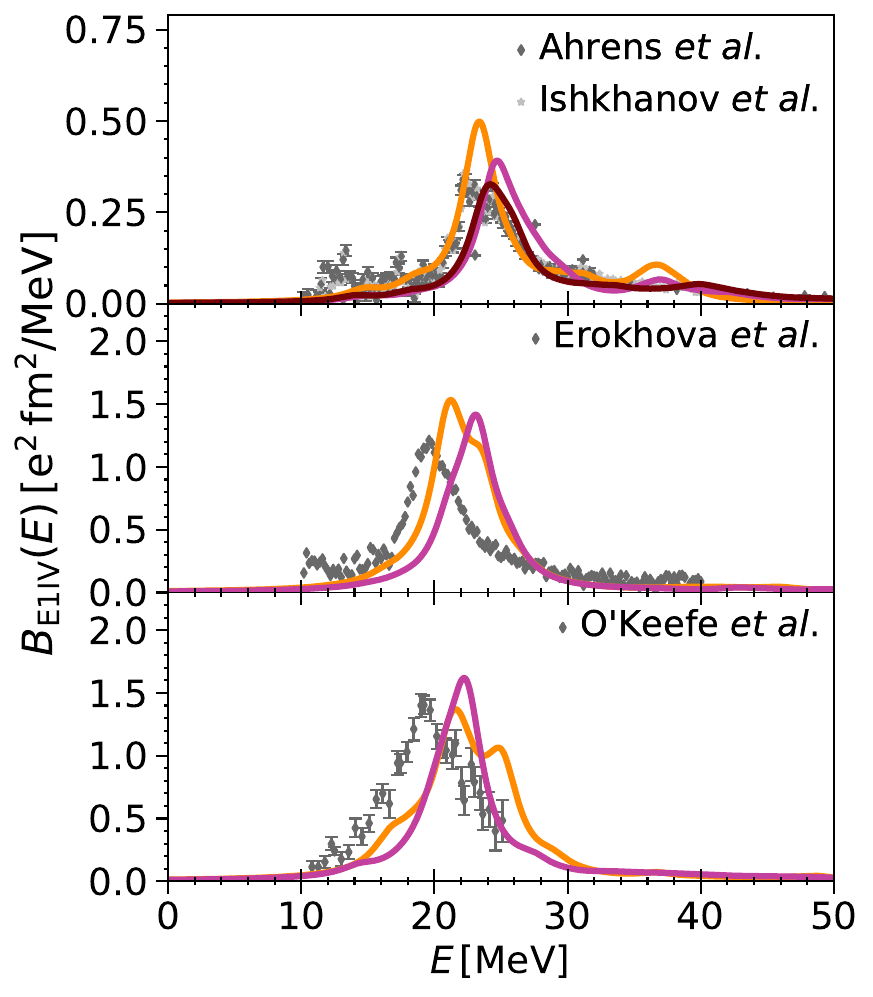}
  \end{minipage}
  \hspace{-0.01\linewidth}
  \begin{minipage}{0.33\textwidth}
    \centering
    \includegraphics[width=\linewidth]{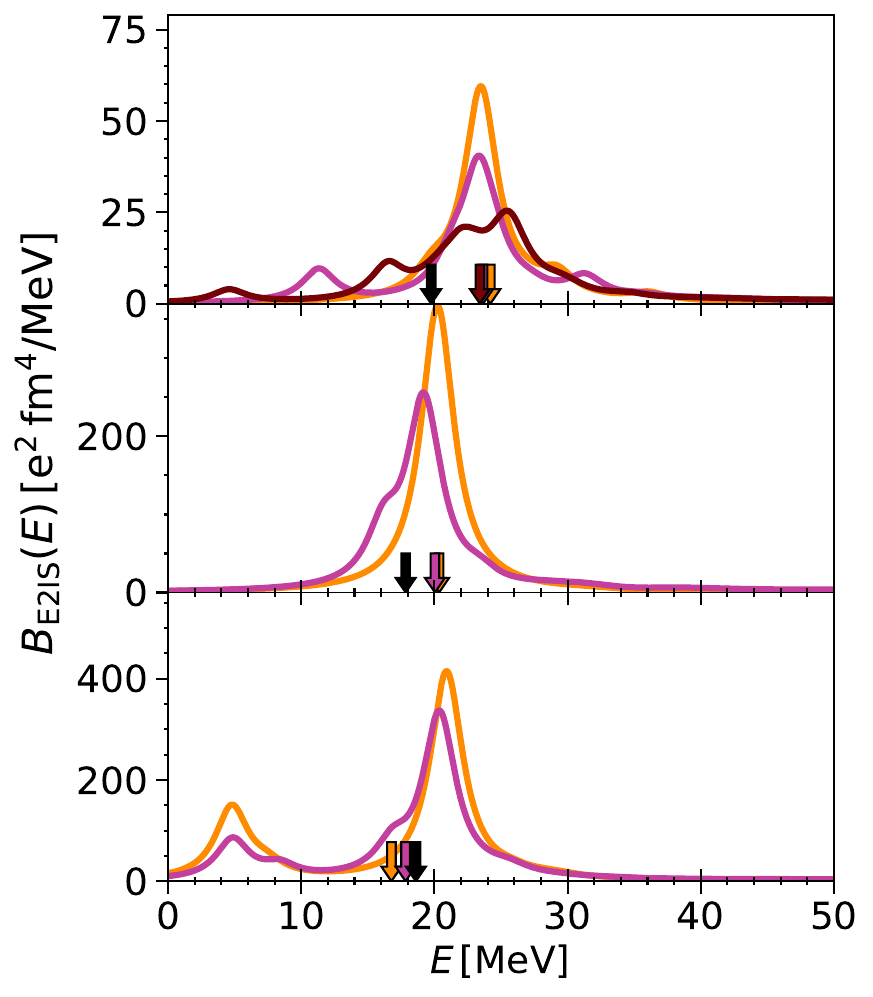}
  \end{minipage}
  \caption{Transition strengths for HF-RPA compared to IM-STDA for the nuclei $\nucl{O}{16}$, $\nucl{Ca}{40}$ and $\nucl{Ca}{48}$ using the EMN[500] interaction. For $\nucl{O}{16}$, also IM-CI(4p4h) is shown. The left-hand side displays the isoscalar monopole, the center the isovector dipole, and the right-hand side the isoscalar quadrupole resonance. All distributions are folded with $\Gamma = 3 \MeV$. The colored arrows show the corresponding centroid energies, the black arrows display the experimental centroids \cite{Lui2001, Youngblood2001, Lui2011}, and the experimental strengths are shown in gray \cite{Erokhava2003, Ahrens1975, Ishkhanov2002, Keefe1987}. The data for the dipole resonances were taken from the CDFE database \cite{CDFE}.}
  \label{fig: HF-RPA vs. IM-STDA vs. IM-CI(5p5h)}
\end{figure*}

\section{Comparison to Experimental Data \label{sec: Benchmarking with Experimental Data}}

We compare our results for HF-RPA and IM-STDA to experimental data. Figure \ref{fig: HF-RPA vs. IM-STDA vs. IM-CI(5p5h)} presents isoscalar monopole, isovector dipole as well as isoscalar quadrupole strengths for the nuclei $\nucl{O}{16}$ (top row), $\nucl{Ca}{40}$ (middle row), and $\nucl{Ca}{48}$ (bottom row). We plot the standard HF-RPA together with IM-STDA, using a 2p2h model-space truncation of $\twophenergynum{300}$. As discussed before, the strengths are converged for this truncation. Additionally, for $\nucl{O}{16}$, results for IM-CI(4p4h) are shown. For the isovector dipole mode, we compare directly to the experimental strength distribution, resulting from the photo-absorption cross section. For the other modes, only centroid energies are available from experiment, indicated as black arrows in the figure. 

The comparison to those experimental centroid energies requires some caution, since they are based on the specific energy intervals accessible in the respective experiment. For extracting the centroid energies from our calculation, we include energies up to $50\MeV$, which covers the dominant strength components; however, it does not exactly match the experimental energy ranges. We also note that the strength distribution contains much more information than just the centroid, and a good agreement of the centroid does not necessarily imply a realistic strength distribution.  

For all cases, except the quadrupole mode of $\nucl{Ca}{48}$, the calculations produce centroids at higher energies than the experiment, with very similar values for HF-RPA and IM-STDA. For $\nucl{O}{16}$, the IM-CI(4p4h) result also appears at similar energies as for the other methods. For the isovector dipole mode of this nucleus, the experimental strength distribution can be obtained directly from the measured cross sections. In this case, we find that the position of the HF-RPA distribution aligns well with the experimental data, while IM-STDA and IM-CI(4p4h) are slightly shifted toward higher energies. For the dipole modes of $\nucl{Ca}{40}$ and $\nucl{Ca}{48}$, both HF-RPA and IM-STDA strength distributions are shifted to higher energies compared to the experimental distributions by about $2-4 \MeV$. For these nuclei, it might not be sufficient to include 2p2h contributions, and multi-particle-multi-hole excitations might be required for an adequate description of these resonances.

In addition to the EMN[500] interaction \cite{Huether2020}, used throughout this work, in table \ref{tab: Centroids}, we provide a summary of centroid energies with two additional NN+3N interactions often used in the literature, namely the SAT \cite{Ekstroem2015} and EM 1.8/2.0 \cite{Hebeler2011} interactions. For the isovector dipole mode, we do not list experimental centroids, since the corresponding strength distributions are available in figure \ref{fig: HF-RPA vs. IM-STDA vs. IM-CI(5p5h)}. Also for the SAT and EM 1.8/2.0 interactions, the centroids and transition strengths tend to appear at higher energies compared to the measurements. All these interactions yield a reasonable description of ground-state energies, as observed in various works, see e.g. \cite{Hebeler2021_Interaction_Review}. However, studies of excited states, especially in higher-lying regions, are still scarce, and often do not reproduce experimental data as accurately as for ground-state observables. This might be one reason to explain the deviations from the experimental centroids. Additionally, the dominant part of the strength distribution resides above the particle-separation threshold and our methods do not explicitly include the coupling to the continuum.

\begin{table*}[htbp]
\centering
\renewcommand{\arraystretch}{1.2}
\caption{IM-STDA centroid energies in $\mathrm{MeV}$ for different interactions compared to experimental data. EMN[500] refers to the interaction that was used throughout the paper. We use the same parameters as before for all interactions.}
\label{tab: Centroids}
\begin{tabular}{|l|l|l|l|l|l|l|l|l|l|}
\hline
\textbf{Interaction} 
& \multicolumn{3}{c|}{$\boldmath{\nucl{O}{16}}$} 
& \multicolumn{3}{c|}{$\boldmath{\nucl{Ca}{40}}$} 
& \multicolumn{3}{c|}{$\boldmath{\nucl{Ca}{48}}$} \\
\cline{2-10}
& \makebox[1.55cm][l]{E0IS} & \makebox[1.55cm][l]{E1IV} & \makebox[1.55cm][l]{E2IS} & \makebox[1.55cm][l]{E0IS} & \makebox[1.55cm][l]{E1IV} & \makebox[1.55cm][l]{E2IS} & \makebox[1.55cm][l]{E0IS} & \makebox[1.55cm][l]{E1IV} & \makebox[1.55cm][l]{E2IS} \\
\hline
Exp. & 21.13 \cite{Lui2001} & - & 19.76 \cite{Lui2001} & 19.18 \cite{Youngblood2001} & - & 17.84 \cite{Youngblood2001} & 19.88 \cite{Lui2011} & - & 18.61 \cite{Lui2011} \\
EMN[500] & 23.33 & 27.51 & 23.65 & 24.11 & 23.56 & 20.04 & 24.56 & 23.06 & 17.84 \\
SAT & 25.22 & 28.28 & 24.94 & 24.63 & 24.15 & 20.91 & 24.89 & 23.96 & 18.35 \\
1.8/2.0 & 23.04 & 28.95 & 25.55 & 22.14 & 24.99 & 21.75 & 21.81 & 24.56 & 18.58 \\
\hline
\end{tabular}
\end{table*}

\section{Conclusion and Outlook \label{sec: Conclusion and Outlook}}

In this paper, we have presented a new approach for the \textit{ab initio} description of giant resonances, combining the IM-SRG for decoupling the ground state with RPA and CI-type approaches to build the excitation spectrum.     
We have extended RPA up to 2p2h contributions, which allows for a first assessment of the convergence behavior of strength distributions with respect to the particle-hole order. We have demonstrated that, due to the decoupling of the ground state from its particle-hole excitations in IM-SRG, IM-(S)RPA reduces to the simpler IM-(S)TDA, considerably simplifying the computation because of the smaller matrix dimensions and the hermiticity of the eigenvalue problem. Additionally, the decoupling achieved in IM-SRG automatically resolves the well-known issue of SRPA instabilities.
At the same time, IM-(S)TDA is formally equivalent to IM-CI in a model space restricted to 1p1h or 2p2h excitations. We were able to show this equivalence also numerically with slight deviations, traced back to small admixtures of 1p1h and 2p2h contributions in the CI ground state at finite IM-SRG flow parameters. Thus, we have established the correspondence of IM-RPA, IM-TDA, and IM-CI(1p1h) as well as  IM-SRPA, IM-STDA, and IM-CI(2p2h). 

Because the IM-CI framework operates in $m$-scheme rather than in a coupled scheme, higher-order particle-hole ranks are directly accessible, which allows us to further explore the convergence of the transition strengths. We have calculated strength distributions for $\nucl{O}{16}$ including up to 4p4h excitations. For all transition modes, we find that excitations beyond 2p2h still have an effect. Adding 3p3h contributions shifts the strength distributions to lower energies, whereas the inclusion of 4p4h excitations causes only minimal changes. We conclude that at least 3p3h contributions are required, but that this level is already sufficient for a reliable description of the main features of the resonances.

\begin{figure}[t]
  \centering
  \begin{minipage}{0.45\textwidth}
    \centering
    \includegraphics[width=\linewidth]{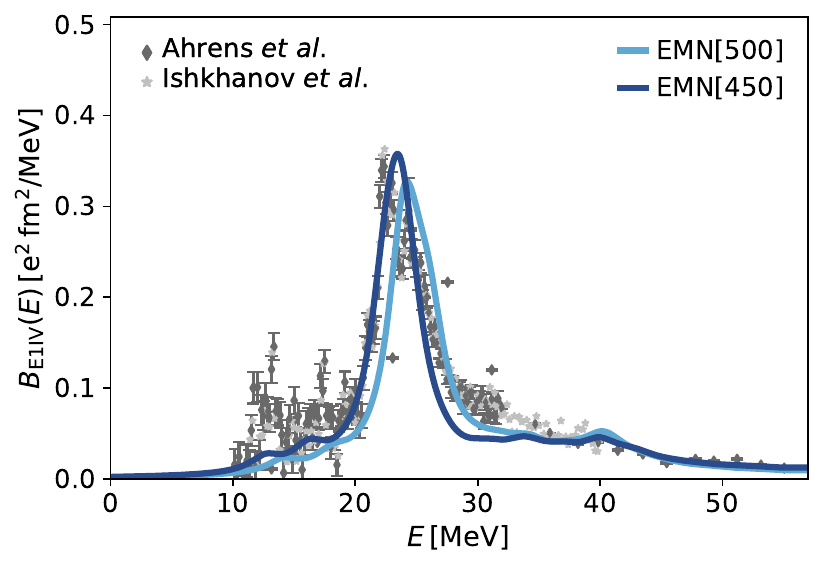}
  \end{minipage}
  \caption{Isovector dipole strength of $\nucl{O}{16}$ using a non-local chiral two- plus three-body interaction with cutoffs of $450 \MeV$ and $500 \MeV$ for IM-CI(3p3h) with $\Gamma = 3 \MeV$. The results are compared to experimental data from \cite{Ahrens1975} and \cite{Ishkhanov2002}.}
  \label{fig: Experimental Benchmarking EMN[450]}
\end{figure}

We have also looked into the interaction-dependence of the centroids for a set of commonly used chiral NN+3N interactions in IM-STDA. However, a more detailed and systematic analysis of the choice of chiral interaction, e.g., through a variation of cutoff and chiral order, requires control of the many-body uncertainties. Ideally, we would use importance-truncated CI (IT-CI) calculations which are converged with respect to the particle-hole expansion. An example for an exploration of the cutoff dependence in converged IT-CI calculations is shown in figure \ref{fig: Experimental Benchmarking EMN[450]} for the isovector dipole response of $\nucl{O}{16}$. In addition to the EMN[500] interaction employed so far, we have also used the corresponding non-local NN+3N interaction at $\NLO{3}$ with a cutoff of $450 \MeV$, called EMN[450] \cite{Entem_Machleidt,Huether2020}. We find that lowering the cutoff shifts the response to lower energies and significantly improves the agreement with experimental data in this case. We will extend these studies in the future.      

A second exciting avenue for future applications is open-shell nuclei. The CI calculations in $m$-scheme are agnostic to the closed- or open-shell character of the nucleus under investigation -- the model space dimension will change, but the method can be directly applied to open-shell systems. The IM-SRG evolution in the present study was limited to the single-reference formulation of the IM-SRG, which is restricted to closed-shell nuclei. For open-shell nuclei, we can adopt the multi-reference formulation of the IM-SRG used, e.g., in the IM-NCSM \cite{Gebrerufael2017}. This will enable the systematic extension to open-shell nuclei with the level of control and convergence presented here. A follow-up study addressing open-shell carbon and oxygen isotopes is in preparation.

\begin{acknowledgments}

This work is supported by the Deutsche Forschungsgemeinschaft (DFG, German Research Foundation) through the DFG Sonderforschungsbereich SFB 1245 (Project ID 279384907) and the BMBF through Verbundprojekt 05P2024 (ErUM-FSP T07, Contract No. 05P24RDB). Numerical calculations have been performed on the LICHTENBERG II cluster at the computing center of the TU Darmstadt.

\end{acknowledgments}

\clearpage

\bibliography{bib_nucl.bib}

\end{document}